\documentclass[conference]{IEEEtran}
\IEEEoverridecommandlockouts
\usepackage{cite}
\usepackage{amsmath,amssymb,amsfonts,latexsym}
\usepackage{algorithmic}
\usepackage{graphicx}
\usepackage{subcaption}
\usepackage{textcomp}
\usepackage{xcolor}
\def\BibTeX{{\rm B\kern-.05em{\sc i\kern-.025em b}\kern-.08em
    T\kern-.1667em\lower.7ex\hbox{E}\kern-.125emX}}

\usepackage{mathtools}
\usepackage{comment}
\usepackage{hyperref}
\usepackage{booktabs} 
\usepackage{url}            

\ifCLASSINFOpdf
\else
\fi

\usepackage{amssymb}
\usepackage{amsmath}
\usepackage{titlesec}
\usepackage{url}
\usepackage{makecell}
\usepackage{xcolor}

\begin{document}
\title{Differentiable Quantum Architecture Search with Quantum Transfer Learning for Brain Foundation Model}

\author{Junghoon Justin Park$^1$, Taeyang Lee$^2$, Kyumin Lee$^3$, Anna Jung$^4$, Yeonghyeon Park$^5$, Jiook Cha$^{1,2,6}$\\
\small $^1$Interdisciplinary Program in Artificial Intelligence, Seoul National University \\$^2$Department of Psychology, Seoul National University \\ $^3$School of Civil, Architectural Engineering and Landscape Architecture, Sungkyunkwan University \\
$^4$Department of English Language and Literature, Seoul National University \\$^5$Department of Biosystems Engineering, Seoul National University \\ $^6$Department of Brain and Cognitive Sciences, Seoul National University \\
\small \texttt{utopie9090@snu.ac.kr, rlaxodid5539@snu.ac.kr, supermini713@skku.edu,} \\ \small \texttt{annajung227@snu.ac.kr, mandy1002@snu.ac.kr, connectome@snu.ac.kr}
}


\maketitle

\begin{abstract}
Brain foundation models are bottlenecked in clinical deployment by data scarcity and the parameter overhead of classical classification heads. Quantum transfer learning is a candidate solution, but the manual, heuristic design of task-specific Variational Quantum Circuits (VQCs) remains a barrier, associated with barren plateaus and unclear hardware compatibility. We address this by extending the Q-DIVER framework, combining quantum transfer learning with Differentiable Quantum Architecture Search (DiffQAS) to jointly search circuit topology and training hyperparameters during end-to-end fine-tuning of large-scale EEG foundation models in noiseless simulation. Across three EEG classification benchmarks, the resulting fixed-topology quantum classifiers reach test performance competitive with a classical multi-layer-perceptron head on the same DIVER-1 backbone---strongest on ADFTD, trailing on the other two---using roughly 50$\times$ fewer classification-head parameters (2.10M) and roughly 3$\times$ fewer total trainable parameters. The extended Q-DIVER approach is thus a parameter-efficient alternative to classical heads for EEG classification with large pretrained backbones, though validation under realistic hardware noise remains future work.
\end{abstract}


%
\IEEEpeerreviewmaketitle

\section{Introduction}
Brain foundation models have emerged as an influential paradigm in computational neuroscience, shifting the focus from task-specific signal processing to large-scale universal representation learning. A brain foundation model is a deep learning system pre-trained on massive, heterogeneous datasets of neural signals—such as electroencephalography (EEG) or functional magnetic resonance imaging (fMRI)—spanning thousands of subjects and diverse experimental contexts \cite{zhou2025brainfoundationmodel}, typically via self-supervised pretext tasks such as masked signal reconstruction or contrastive learning \cite{liu2026eegfoundationmodel, shen2026}; representative architectures include LaBraM (a temporal-spatial transformer with a neural tokenizer) \cite{LaBraM} and SwiFT (a Swin 4D Transformer for fMRI) \cite{SwiFT, SwiFTV2}.
Such models extract universal spatiotemporal brain activity patterns, enabling generalization across downstream clinical tasks (e.g., disease diagnosis, motor imagery decoding) from minimal task-specific labeled data \cite{liu2026eegfoundationmodel, zhou2025brainfoundationmodel}.

Despite this potential, brain foundation models face challenges from data scarcity and architectural mismatch during adaptation: fine-tuning is bottlenecked by limited labeled clinical data \cite{liu2026eegfoundationmodel}, and classical heads (MLPs, ReLU networks) are notoriously poor at capturing the periodic, oscillatory patterns fundamental to brain signals \cite{Ziyin2020} while incurring substantial parameter overhead \cite{Q-DIVER}.

Quantum transfer learning is one candidate approach to these limitations, integrating the high-dimensional expressive power of quantum circuits into brain foundation model pipelines. It involves transferring learned representations from a pre-trained classical encoder—functioning as a fixed feature extractor—into a Variational Quantum Circuit (VQC) that serves as a classification or regression head \cite{Mari2020transferlearningin}. The approach is motivated in part by theoretical results suggesting quantum models can achieve favorable sample-efficiency scaling under certain problem structures \cite{Abbas, Huang, Caro}, though those results describe specific theoretical settings and do not on their own guarantee an advantage on real-world data such as EEG. Parameterized quantum gates are mathematically periodic unitary rotations (sines and cosines), which has led to the hypothesis that they provide a useful inductive bias for the periodic oscillations in EEG and fMRI data \cite{Schuld}; a theoretical quantum advantage has also been shown for learning certain periodic functions \cite{Lewis}. That result, though, is a narrow theoretical construction, and neither claim has actually been established for EEG data specifically. Fine-tuning a brain foundation model with quantum classifiers has, for instance, achieved predictive performance comparable to classical models while using approximately 50$\times$ fewer task-specific parameters in the classification head \cite{Q-DIVER}.

However, the effectiveness of quantum transfer learning is highly dependent on the topology of the quantum circuit, and manually designing a task-optimal ansatz is a heuristic process that requires deep domain expertise \cite{Sim2019}. To maximize the robustness and trainability of variational quantum algorithms within the limits of current noisy quantum hardware, quantum architecture search aims to automate the design of near-optimal circuit architectures, and has been reported to help alleviate the negative impacts of quantum noise and barren plateaus without requiring manual ansatz engineering \cite{Du}. In particular, Differentiable Quantum Architecture Search (DiffQAS) aims to automate the discovery of optimal circuit topologies during end-to-end training \cite{Zhang2022_DiffQAS}. By relaxing the discrete search for gates into a continuous, differentiable framework, DiffQAS enables the simultaneous optimization of the circuit’s structural connectivity and its trainable parameters using gradient descent \cite{SamChen_DiffQAS_QLSTM}. This automated approach is intended to let the model balance expressivity and trainability while tailoring the quantum architecture to the brain foundation model’s feature space \cite{Du, Q-DIVER}; whether that promise is realized in practice, for barren plateaus specifically, is not something we verify here (see Conclusion).

In this work, we extend Q-DIVER \cite{Q-DIVER}, which first demonstrated the feasibility of combining the pretrained DIVER-1 encoder with a Quantum Time-series Transformer (QTSTransformer) classification head and DiffQAS-based circuit optimization on a single motor imagery dataset. While Q-DIVER established that a quantum readout head can match classical multi-layer perceptron performance with $50\times$ fewer task-specific parameters in the classification head, its evaluation was limited to one dataset, a single hyperparameter configuration, and single-run evaluation. We address these limitations through three principal advances. First, we nest DiffQAS inside an Optuna hyperparameter optimization loop that jointly searches over both classical training parameters and quantum circuit configurations, removing the reliance on manually chosen hyperparameters. Second, we extract the highest-weight circuit discovered by DiffQAS into a single fixed-topology model (ConfigurableQTSTransformer) and evaluate it with repeated training runs, reporting mean and standard deviation rather than single-run figures. Third, we scale the evaluation from a single dataset to three EEG classification benchmarks---spanning motor imagery, dementia detection, and cognitive stress assessment---to assess the generality of the quantum transfer learning framework across diverse clinical tasks and dataset sizes.

\section{Background}

\subsection{Variational Quantum Circuits}
Variational quantum circuits (VQCs) are a foundational paradigm in quantum machine learning, comprising three stages: data encoding $U(\vec{x})$, a parameterized ansatz $W(\Theta)$ with $M$ trainable gate layers, and measurement of Hermitian observables $\hat{H}_k$ \cite{Abbas, Cerezo}. Given classical input $\vec{x}$, the circuit prepares $|\psi(\vec{x},\Theta)\rangle = W(\Theta)U(\vec{x})|0\rangle^{\otimes n}$, projecting the data into an exponentially large Hilbert space \cite{Schuld, Q-DIVER}. The model output is the vector of expectation values $\vec{f}(\vec{x};\Theta) = (\langle\hat{H}_1\rangle,\ldots,\langle\hat{H}_n\rangle)$, where $\langle\hat{H}_k\rangle = \langle\psi|\hat{H}_k|\psi\rangle$ is estimated via repeated measurement (shots) or state-vector simulation, and training optimizes $\Theta$ to minimize a loss $\mathcal{L}(\vec{x},y;\Theta)$ via standard classical optimizers.

\subsection{Quantum Transfer Learning}
Quantum transfer learning is a hybrid framework combining the representational strengths of pre-trained classical models with the expressive power of VQCs, introduced through the ``dressed quantum circuit" approach in which a classical feature extractor processes high-dimensional data before mapping it into a lower-dimensional quantum state space for a task-specific quantum circuit \cite{Mari2020transferlearningin}. In a typical pipeline for brain decoding, a pre-trained brain foundation model acts as a fixed classical encoder that compresses raw neural signals into feature vectors, which are then encoded into the Hilbert space and processed by a VQC serving as the classification or regression head \cite{Q-DIVER}.

Prior research has demonstrated the applicability of quantum transfer learning across diverse domains, including high-resolution medical image classification \cite{Azevedo} and adversarial robustness in image classification \cite{Khatun}---the sample-efficiency, periodicity, and parameter-reduction motivations for applying it specifically to brain foundation models were already introduced above.

\subsection{Differentiable Quantum Architecture Search (DiffQAS)}
Despite the promise of VQCs, the effectiveness of a quantum head is heavily dictated by its circuit topology. Traditional quantum architecture search methods often rely on discrete optimization techniques, such as evolutionary algorithms or reinforcement learning, which are computationally expensive and difficult to scale \cite{Du, Martyniuk}. Differentiable Quantum Architecture Search (DiffQAS) addresses these limitations by relaxing the discrete search space into a continuous framework \cite{Zhang2022_DiffQAS}; Methods details the resulting search procedure.

Zhang et al. \cite{Zhang2022_DiffQAS} introduced DiffQAS, assigning learnable probability weights to candidate operations in a ``supercircuit" for joint optimization of structural connectivity and gate parameters via gradient descent. Subsequent work extended DiffQAS to quantum reinforcement learning \cite{Sun}, to a Gumbel-Softmax relaxation for efficient sub-circuit inference (QuantumDARTS) \cite{QuantumDARTS}, and to sequential models (DiffQAS-QLSTM) \cite{SamChen_DiffQAS_QLSTM}.

When applied to fine-tuning brain foundation models, DiffQAS offers several advantages reported in the broader literature. It can automate the design of quantum heads, avoiding the manual trial-and-error usually involved in VQC development \cite{Martyniuk, QuantumDARTS}.
It is also, in principle, compatible with hardware-aware optimization: a gradient-based topology search could be tailored to the connectivity and noise profile of a given NISQ processor \cite{Martyniuk, Q-DIVER}, though our own experiments run entirely in noiseless simulation and were not built around any particular hardware. By integrating DiffQAS with quantum transfer learning, the Q-DIVER framework tries to evolve a quantum head calibrated to the spatiotemporal feature distributions of the brain foundation model while keeping parameter efficiency high \cite{Q-DIVER}; how well that works out in practice is what the Results section reports.

Several challenges bound how far this line of work can currently go.
Quantum architecture search is still an active area \cite{Martyniuk}, with the cost of evaluating candidates and the transferability of searched circuits across tasks unresolved. On the neural-signal side, EEG foundation models still face open problems of cross-subject generalization, heterogeneous channel montages, and standardized evaluation \cite{liu2026eegfoundationmodel}, while montage-agnostic and cross-scale classical models continue to raise the bar that any quantum head must clear \cite{REVE, CSBrain}. Quantum transfer learning is likewise still being mapped out beyond vision \cite{Buonaiuto}, and DiffQAS has been carried into asynchronous quantum reinforcement learning \cite{SamChen_DiffQAS_A3C}; these are the opportunities that a validated Q-DIVER extension would open up.

\section{Methods}
\begin{figure*}[t]
\centering
\includegraphics[width=0.78\textwidth]{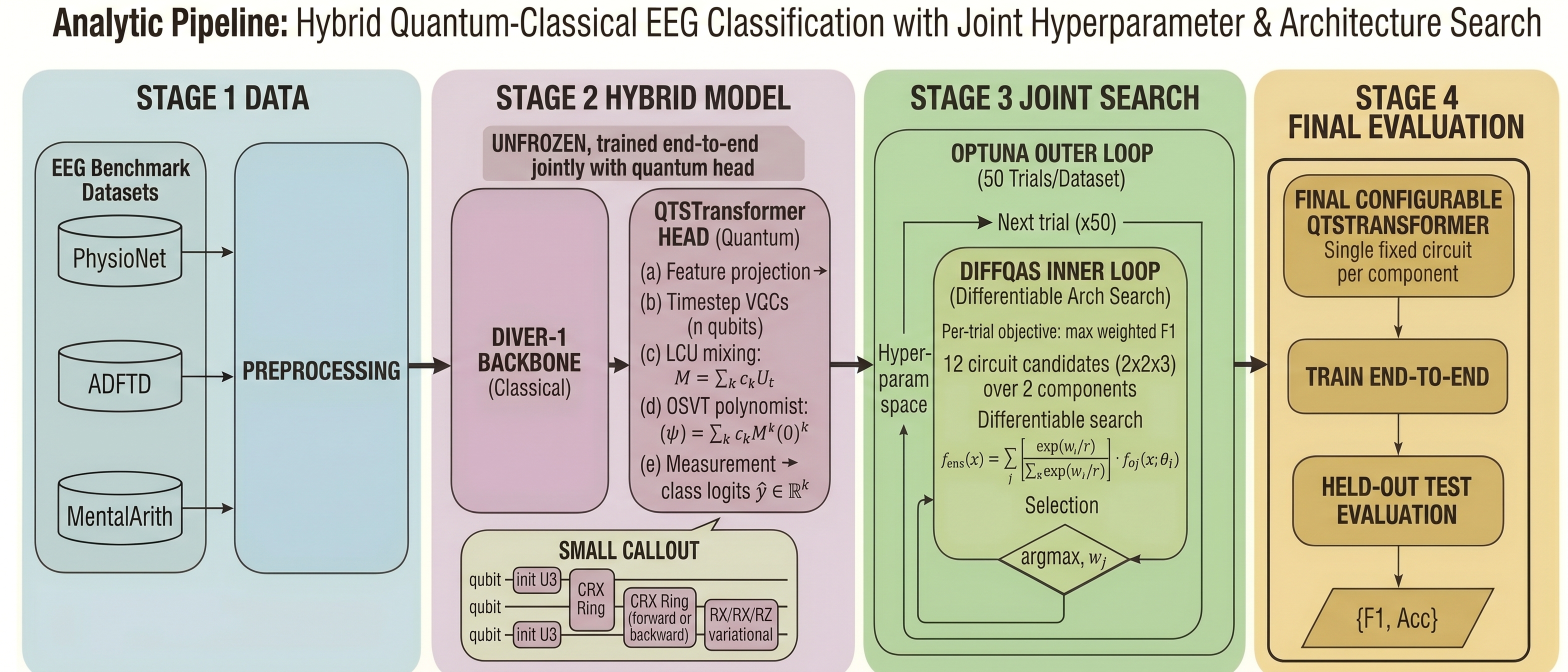}
\caption{Four-stage pipeline. (1) Data: aggregate three benchmark EEG datasets, apply standardized preprocessing. (2) Hybrid Model: DIVER-1 backbone (unfrozen) with QTSTransformer classification head. (3) Joint Search: nested Optuna (outer) + DiffQAS (inner) loop over hyperparameters and circuit components. (4) Final Evaluation: fix the best-performing circuit, train end-to-end, and evaluate on a held-out test set.}
\label{fig:pipeline}
\end{figure*}

We propose a hybrid quantum-classical framework coupling an unfrozen, pretrained classical backbone with a parameterized quantum transformer head, whose configuration is discovered via joint hyperparameter and differentiable architecture search rather than manual design (Fig.~\ref{fig:pipeline}); Results reports how well this generalizes across the three benchmark datasets.

\subsection{DIVER-1 Foundation Model}
We adopt DIVER-1~\cite{diver1} as the backbone for EEG feature extraction: an electrophysiology foundation model pretrained via self-supervised masked patch reconstruction (raw time series, FFT, and STFT domains) on 5.3k hours of iEEG and 54k hours of scalp EEG from over 17,700 subjects. Its architecture---patch encoding, spectral/spatial embedding enhancement, a stack of MOIRAI blocks~\cite{moirai} with any-variate attention and Gated Linear Units~\cite{shazeer2020glu}, and multi-output projection heads---is detailed in \cite{diver1}; in this study we use the DIVER-1 EEG variant with $d_\text{model} = 512$ and 12 transformer layers (51.36M parameters), with a patch size of $P = 500$ (corresponding to 1-second windows at 500 Hz sampling rate).

We adopt DIVER-1 not only for its performance but for its unified spatio-temporal-spectral representations, which exhibit complex, high-order interactions across channels, time, and frequency that are difficult to capture with linear or low-order models---complementing our QML-based fine-tuning, which is designed to model such interactions via high-dimensional quantum feature embeddings.

\subsection{Quantum Time-Series Transformer}

We employ the Quantum Time-series Transformer (QTSTransformer)~\cite{QTSTransformer} as the quantum classification head attached to the DIVER-1 backbone, replacing the standard MLP classifier. It implements a quantum analogue of self-attention through three stages: unitary temporal embedding, time-sequence mixing via Linear Combination of Unitaries (LCU) \cite{Childs}, and non-linear processing via Quantum Singular Value Transformation (QSVT) \cite{Gilyen}.

\paragraph{Unitary temporal embedding}
Given the DIVER-1 output $H_\text{class} \in \mathbb{R}^{B \times C \times N \times d_\text{model}}$, we reshape it to $\mathbf{X} \in \mathbb{R}^{B \times (C \cdot d_\text{model}) \times N}$ and transpose to obtain a sequence of $N$ feature vectors. A learnable linear projection with dropout and sigmoid activation maps each feature vector $\mathbf{x}_t$ to quantum rotation parameters $\boldsymbol{\theta}_t = \sigma(W \cdot \text{Dropout}(\mathbf{x}_t) + b)$, where $\sigma(\cdot)$ bounds parameters to $[0,1]$; these define a VQC $U_t(\boldsymbol{\theta}_t)$ encoding the $t$-th timestep into a unitary transformation on $n$ qubits.

\paragraph{Time-sequence mixing via LCU}
To model temporal correlations, the QTSTransformer employs the LCU primitive as a quantum-native attention mechanism \cite{Childs}. Rather than computing a pairwise attention matrix, LCU prepares a superposition of all timestep unitaries weighted by learnable complex coefficients $\{\alpha_t\}_{t=0}^{N-1}$: $M = \sum_{t=0}^{N-1} \alpha_t \, U_t(\boldsymbol{\theta}_t)$, where $|\alpha_t|^2$ is the attention weight for timestep $t$. The mixed operator $M$ is applied to $|\psi_0\rangle = |0\rangle^{\otimes n}$, producing a state that encodes information from all timesteps through quantum interference.

\paragraph{Non-linearity via QSVT}
To introduce non-linear processing analogous to classical activation functions, the QTSTransformer applies a QSVT~\cite{Gilyen} polynomial $P_d$ of degree $d$ to the mixed operator: $|\psi_\text{out}\rangle = P_d(M)\,|\psi_0\rangle = \sum_{k=0}^{d} c_k \, M^k |\psi_0\rangle$, where $\{c_0, \ldots, c_d\}$ are trainable coefficients, enabling the model to capture higher-order interactions between timesteps without collapsing the quantum state.

\paragraph{Quantum Feed-Forward and readout}
After QSVT processing and state normalization, the quantum state passes through a Quantum Feed-Forward (QFF) circuit with learnable parameters, followed by measurement of Pauli expectation values $\langle\sigma_X\rangle$, $\langle\sigma_Y\rangle$, $\langle\sigma_Z\rangle$ on each qubit, producing a $3n$-dimensional feature vector. A final linear layer maps this to class logits: $\mathbf{y} = W_\text{out}[\langle\sigma_X^{(1)}\rangle, \ldots, \langle\sigma_Z^{(n)}\rangle]^\top + \mathbf{b}_\text{out}$.

\paragraph{Integration with DIVER-1}
The QTSTransformer replaces the standard MLP classification head. The full hybrid model is trained end-to-end---DIVER-1 backbone weights unfrozen, classical and quantum parameters updated jointly via AdamW with mixed-precision training---letting the backbone adapt specifically for the quantum readout, unlike the frozen-backbone approach common in standard transfer learning.

\subsection{Differentiable Quantum Architecture Search and Hyperparameter Optimization}

\subsubsection{DiffQAS}
Rather than fixing the quantum circuit topology \emph{a priori}, we employ
DiffQAS~\cite{Zhang2022_DiffQAS, SamChen_DiffQAS_QLSTM} to search for
task-adapted gate configurations. DiffQAS relaxes the discrete architecture
selection into a continuous optimization problem by maintaining a weighted
ensemble of circuit candidates.

\paragraph{Search space}
Each quantum circuit in the QTSTransformer consists of three configurable
components---an optional initialization layer ($U3(\theta, \phi, \lambda)$, learnable, or none), an entangling layer (CRX forward or backward ring), and a variational rotation layer ($R_X$, $R_Y$, or $R_Z$)---yielding $2 \times 2 \times 3 = 12$ candidate circuits per
component. Since the timestep circuit and QFF circuit are searched
independently, the total search space contains $12 \times 12 = 144$ joint
configurations.

\paragraph{Differentiable selection}
Let $\{f_{\mathcal{C}_j}(\mathbf{x}; \theta_j)\}_{j=1}^{12}$ denote the outputs of the 12 candidate circuits for a given component. DiffQAS assigns learnable structural weights $\{w_j\}_{j=1}^{12}$ to each candidate and computes the effective output as a softmax-weighted ensemble, $f_\text{ens}(\mathbf{x}) = \sum_{j=1}^{12} \frac{\exp(w_j / \tau)}{\sum_{k=1}^{12} \exp(w_k / \tau)} \, f_{\mathcal{C}_j}(\mathbf{x}; \theta_j)$, where $\tau$ is a temperature parameter. The softmax values of this expression, not the raw $w_j$, are the structural weights reported in Table~\ref{tab:optuna_results}, which is why their uniform baseline is $1/12$. During an initial warmup phase (the first several epochs), all weights are kept uniform at $1/12$ so circuit parameters can stabilize before architecture differentiation begins; after training, the final discrete architecture is obtained by selecting the candidate with the largest structural weight, $\mathcal{C}_\text{final} = \arg\max_j w_j$.

\subsubsection{Optuna hyperparameter optimization}

The DiffQAS architecture search is nested within an Optuna~\cite{Optuna}
hyperparameter optimization framework that simultaneously tunes both
classical training parameters and quantum circuit configurations. We employ
the Tree-structured Parzen Estimator (TPE)~\cite{bergstra2011tpe} sampler
with Hyperband pruning~\cite{li2018hyperband} to efficiently explore the
joint search space over 50 trials per dataset.

\paragraph{Search space}
The joint search spans $n_\text{qubits} \in \{6, 8, 10\}$, degree $d \in \{2, 3\}$, batch size $\in \{32, 64\}$, learning rate $\in \{2\text{e-}5, 5\text{e-}5, 1\text{e-}4, 2\text{e-}4\}$, weight decay $\in \{0.005, 0.01, 0.02, 0.05, 0.1, 0.3\}$, dropout $\in \{0.05, 0.1, 0.15, 0.2\}$, and warmup epochs $\in \{3, 5\}$, giving $2{,}304$ unique configurations. The number of ansatz layers (2) and QFF layers (1) are held fixed based on prior experiments~\cite{Q-DIVER}. Each trial trains the full DIVER-1 + DiffQAS-QTSTransformer model end-to-end for up to 50 epochs with early stopping (patience~=~15, criterion~=~validation F1).

\paragraph{Optimization pipeline}
Optuna proposes a hyperparameter configuration (quantum plus training parameters); the DiffQAS-QTSTransformer is initialized with 12 candidate circuits per component under that configuration; the model trains end-to-end while DiffQAS jointly learns circuit parameters and structural weights; each trial reports its best validation F1 to Optuna, with Hyperband pruning unpromising trials early; after 50 trials, the best configuration---hyperparameters plus discovered circuit architecture---is extracted.

\paragraph{Final evaluation}
For each dataset, the best-performing trial's hyperparameters and the DiffQAS-discovered circuit architecture (i.e., the candidate with the highest structural weight for both the timestep and QFF components) are extracted into a ConfigurableQTSTransformer---a model that executes only the single selected circuit per component, eliminating the 12-candidate ensemble overhead.

\subsection{Experimental Setup}
We evaluate the proposed framework on three EEG classification benchmarks
that span diverse clinical and cognitive tasks. All datasets follow subject-independent splits
(no subject appears in more than one split).

Raw signals are resampled to 500~Hz where necessary, following the input
resolution used in DIVER-1. Preprocessing is then performed using a
consistent pipeline including amplitude normalization, 0.3--0.5~Hz high-pass filtering,
60~Hz notch filtering, and conservative amplitude clipping.

Preprocessing follows the same protocol as prior works such as CBraMod for all datasets except ADFTD, which follows the protocol used in LEAD~\cite{LEAD}, ensuring comparability with existing EEG foundation model benchmarks.

\paragraph{PhysioNet Motor Imagery (PhysioNet-MI) \cite{Schalk2004, PhysioNet}} A 4-class, 64-channel motor-imagery task (109 subjects, ${\sim}$17k / 4k / 5k train/val/test samples, cross-entropy loss). Trials cover four classes (left fist, right fist, both fists, both feet), span 4~s, and were originally sampled at 160~Hz; each trial yields $N=4$ temporal patches at $P=500$.

\paragraph{ADFTD \cite{ADFTDdata}} A 3-class, 19-channel, 8-second dementia-detection task (88 subjects, 5,169 / 1,582 / 1,938 train/val/test samples, cross-entropy loss, 23--42\% class imbalance). We use only the resting-state eyes-closed condition and evaluate at the sample level rather than the subject level.

\paragraph{MentalArithmetic \cite{MentalArith}} A binary, 19-channel, 5-second cognitive-stress task (36 subjects, 1,343 / 172 / 192 train/val/test samples, binary cross-entropy loss) collected under rest and mental-arithmetic conditions. It is the smallest benchmark (1,707 samples) and shows the most severe imbalance (75\% rest, 25\% arithmetic).

\paragraph{Implementation Details}
All experiments are conducted on an NVIDIA GB10 (Jetson) device with
119\,GB of unified CPU/GPU memory. The hybrid model is implemented in
PyTorch (v2.x) with mixed-precision training (AMP).
Quantum circuit simulation is performed using
PennyLane~\cite{pennylane} (v0.42.3).
Optuna~\cite{Optuna} (v3.x) is used for hyperparameter optimization.

During the Optuna+DiffQAS search phase, each trial trains the full
DIVER-1 + DiffQAS-QTSTransformer model for up to 50 epochs with
early stopping (patience~=~15, criterion~=~validation sample-weighted F1 score).
We run 50 trials per dataset using the TPE sampler and Hyperband pruner.
The AdamW optimizer is used throughout, with a cosine annealing
learning rate schedule. Label smoothing ($\epsilon = 0.1$) is applied
for multi-class tasks.

For the final evaluation, the discovered single-circuit
ConfigurableQTSTransformer is trained for up to 100 epochs with early stopping (patience~=~20).

\section{Results}

\subsection{Optuna+DiffQAS Architecture and Hyperparameter Search}
Table~\ref{tab:optuna_results} summarizes the results of the joint
Optuna hyperparameter and DiffQAS architecture search across all three
datasets. For each dataset, 50 Optuna trials were conducted, with the
best trial selected by validation F1 score.

\begin{table}[t]
\centering
\caption{Optuna+DiffQAS search results: selected hyperparameters,
DiffQAS-discovered circuit architectures, and structural weights per dataset.
Uniform weight baseline is $1/12 \approx 0.083$.}
\label{tab:optuna_results}
\resizebox{\columnwidth}{!}{
\begin{tabular}{lccc}
\toprule
& \textbf{PhysioNet-MI} & \textbf{ADFTD} & \textbf{MentalArithmetic} \\
\midrule
\multicolumn{4}{l}{\textit{Hyperparameters}} \\
\midrule
$n_\text{qubits}$ & 10 & 10 & 6 \\
Degree $d$ & 3 & 3 & 3 \\
Batch size & 64 & 32 & 64 \\
Learning rate & $1\text{e-}4$ & $2\text{e-}4$ & $2\text{e-}4$ \\
Weight decay & 0.3 & 0.005 & 0.1 \\
Dropout & 0.1 & 0.2 & 0.15 \\
Warmup epochs & 3 & 5 & 3 \\
\midrule
\multicolumn{4}{l}{\textit{DiffQAS discovered architectures}} \\
\midrule
Timestep circuit & U3+CRX\_fwd+RX & no-U3+CRX\_fwd+RX & U3+CRX\_fwd+RY \\
TS weight & 0.104 & 0.088 & 0.089 \\
QFF circuit & U3+CRX\_fwd+RX & U3+CRX\_fwd+RX & no-U3+CRX\_fwd+RX \\
QFF weight & 0.095 & 0.092 & 0.087 \\
\bottomrule
\end{tabular}
}
\end{table}

\paragraph{Hyperparameter patterns.}
Several consistent trends emerged from the search. First,
degree $d = 3$ was selected in all three datasets, and
$n_\text{qubits} = 10$ was selected in two of three (all but
MentalArithmetic), indicating that higher quantum expressivity generally
benefits EEG classification. Only MentalArithmetic preferred
$n_\text{qubits} = 6$, likely because its small training set
(1,343 samples) benefits from reduced model capacity.
Second, fANOVA importance analysis identified weight decay as the single most influential hyperparameter on all three datasets (29--34\%), with learning rate, circuit degree, and dropout forming a secondary tier (10--23\%) and $n_\text{qubits}$, batch size, and warmup epochs least influential ($<13\%$ each); regularization strength, rather than any single circuit-expressivity parameter, thus most strongly shapes downstream performance.

\paragraph{Discovered circuit architectures.}
Across the three transfer-learning tasks, the DiffQAS search converges to a recurring family of circuit topologies: CRX forward-ring entanglement in both the timestep and QFF circuits on all three datasets, and $R_X$ variational gates in all three QFF circuits, with MentalArithmetic the only dataset selecting $R_Y$ for the timestep variational gate (Table~\ref{tab:optuna_results} lists the full per-dataset breakdown). These shared selections describe the circuit topologies that DiffQAS favored when a compact quantum head is fine-tuned on top of a pretrained EEG backbone, and provide an empirical reference point for quantum-head design in this transfer-learning regime. Across all datasets, the learned structural weights stayed close to uniform (0.087--0.104, versus a uniform baseline of 0.083), indicating that no single candidate among the 12 dominated. One interpretation is that, for these tasks, performance depends more on hyperparameter choice than on circuit topology. Alternatively, the search configuration (temperature and warmup length) may limit how strongly candidates separate; exploring these settings is a natural direction for future work.

\subsection{Classification Performance}
Table~\ref{tab:results} presents a unified comparison of the quantum
classification head (DIVER-1 + QTSTransformer) against classical EEG
foundation model baselines across all three datasets. For each dataset,
we report the metrics that are available for both the quantum model
and all classical baselines, enabling direct comparison. All classical baselines use end-to-end fine-tuning. Depending on the original study, the classification head is either a three-layer MLP or a linear head.
Since baseline performance metrics are not uniformly reported across all datasets,
we include only the metrics available in each original study to ensure fair comparison.
For the ADFTD dataset, where prior benchmarks are limited, we additionally reproduce selected baselines to provide a more complete comparison; note that LEAD is included only for ADFTD, as it is designed specifically for Alzheimer's detection. Only the comparison against DIVER-1+MLP isolates the effect of the classification head itself, since it shares the same pretrained backbone, preprocessing, and training protocol as the quantum model. The other baselines (LaBraM, CBraMod, LEAD) use different backbones, and except for the ADFTD reproductions noted below, their numbers come directly from the original publications rather than a re-run under our protocol. Differences against them are therefore about the whole pipeline, backbone included, not the head alone---we include them to show where the quantum-headed pipeline sits relative to the field, not as direct evidence about the quantum head.

\begin{table*}[t]
\centering
\caption{Classification performance across three EEG benchmarks.
The quantum model (DIVER-1 + QTS) is compared against classical EEG
foundation models. Baseline results are taken from the original papers when available, except selected ADFTD baselines reproduced in our implementation; ADFTD
baselines are limited to models evaluated on resting-state EEG. \textit{Acc}, balanced accuracy; \textit{F1}, sample-weighted F1 score; \textit{Sens.}, sample-weighted recall (equal to overall accuracy for single-label multiclass classification). Best result per metric is shown in \textbf{bold}.}
\label{tab:results}
\begin{tabular}{ll|cc|cc|cc}
\toprule
& & \multicolumn{2}{c|}{\textbf{MentalArithmetic (2-cls)}} &
\multicolumn{2}{c|}{\textbf{PhysioNet-MI (4-cls)}} &
\multicolumn{2}{c}{\textbf{ADFTD (3-cls)}} \\
\textbf{Model} & \textbf{Head} &
Acc & AUROC &
Acc & F1 &
Sens. & F1 \\
\midrule
LaBraM~\cite{LaBraM} & MLP &
    $.691 \pm .013$ & $.772 \pm .009$ &
    $.617 \pm .012$ & $.618 \pm .014$ &
    --- & --- \\
CBraMod~\cite{CBraMod} & MLP &
    $.726 \pm .013$ & $.791 \pm .007$ &
    $.642 \pm .009$ & $.643 \pm .010$ &
    $.464 \pm .010$ & $.438 \pm .008$ \\
LEAD \cite{LEAD} & Linear &
    --- & --- &
    --- & --- &
    $.503 \pm .030$ & $.489 \pm .033$ \\
DIVER-1~\cite{diver1} & MLP &
    $\mathbf{.727 \pm .018}$ & $\mathbf{.814 \pm .026}$ &
    $\mathbf{.676 \pm .003}$ & $\mathbf{.678 \pm .004}$ &
    $.482 \pm .019$ & $.479 \pm .016$ \\
\midrule
DIVER-1 & QTS &
    $.704 \pm .032$ & $.744 \pm .031$ &
    $.648 \pm .011$ & $.650 \pm .011$ &
    $\mathbf{.555 \pm .022}$ & $\mathbf{.532 \pm .020}$ \\
\bottomrule
\end{tabular}
\end{table*}

\paragraph{PhysioNet-MI}
On the 4-class motor imagery task, the quantum model outperformed LaBraM (Table~\ref{tab:results}); its margin over CBraMod is within roughly one standard deviation and is best read as a close result rather than a clear win. DIVER-1+MLP achieved the highest performance among all models on this dataset, so this is one of the benchmarks where the quantum head trails the classical head by a clearer margin (see Summary below), even though it still uses roughly $50\times$ fewer parameters in the classification head than the MLP head~\cite{Q-DIVER} (about $3\times$ fewer total trainable parameters, since the 51.36M-parameter backbone is unfrozen in both settings).

\paragraph{ADFTD}
On the 3-class dementia detection task, the quantum model achieved the highest F1 and sensitivity among all evaluated models (Table~\ref{tab:results}), outperforming DIVER-1+MLP, LEAD, and CBraMod; however, the ADFTD result overlaps with LEAD within one standard deviation and is best read as the strongest observed result rather than a statistically separated win. This
suggests that the quantum readout may provide an advantage on
clinical tasks with moderate class imbalance and moderately limited training
data (ADFTD's 5,169 training samples, well above MentalArithmetic's 1,343); as the next section shows, this advantage does not appear to extend to more severe data scarcity. As we did not include a size-matched classical head, the ADFTD gain cannot yet be attributed specifically to the quantum readout; a compact, regularized classical head may perform comparably on mid-sized imbalanced datasets. A parameter-matched classical control, which we leave for future work, would clarify this.

\paragraph{MentalArithmetic}
On binary cognitive stress classification, the quantum model fell below DIVER-1 + MLP, the strongest baseline on this dataset (Table~\ref{tab:results}). The elevated standard deviation reflects instability on this, the smallest dataset (1,343 training samples), where limited data constrains the quantum model's ability to generalize robustly.

\paragraph{Summary}
Across all three benchmarks, the quantum classification head demonstrates competitive performance with classical baselines using either MLP or linear heads, despite using substantially fewer task-specific parameters. It achieves the best performance among all models on ADFTD, though within one standard deviation of the second-best model (LEAD). On PhysioNet-MI it trails DIVER-1+MLP by a clearer, non-overlapping margin while still outperforming LaBraM. On MentalArithmetic, it remains
competitive but falls below DIVER-1+MLP, the strongest baseline on this dataset,
suggesting that the current single-circuit quantum head may be
capacity-limited on tasks with limited training data.

\section{Conclusion}
In this paper, we extended the Q-DIVER framework to evaluate the scalability and generalizability of combining quantum transfer learning with DiffQAS for fine-tuning large-scale brain foundation models, addressing the single-run, single-dataset limitations of prior work via the three advances introduced in the Introduction. On the controlled comparison---the quantum head against a classical multi-layer-perceptron head on the same, unfrozen DIVER-1 backbone---the quantum head is the strongest model on one benchmark (ADFTD) and is competitive with, though often trailing, the MLP head on the remaining two; we take this as evidence that a much smaller quantum head can hold its own against a larger classical one, not as evidence of a general quantum advantage. In the classification head alone, the quantum model uses approximately 50$\times$ fewer parameters (2.10M against 105.02M for the MLP head); because the 51.36M-parameter backbone is unfrozen and trained end-to-end in both settings, the reduction in total trainable parameters is closer to 3$\times$. Beyond this comparison, we contribute a characterization of the circuit topologies that DiffQAS selects in this transfer-learning regime---a recurring CRX-forward-ring, $R_X$-leaning family across the three tasks---as an empirical reference for future quantum-head design.

Several aspects of this work remain open rather than settled.
The near-uniform DiffQAS structural weights indicate that no single candidate among the 12 circuits was strongly preferred. This may reflect a genuine insensitivity of the task to circuit architecture, or it may stem from the search configuration (temperature, warmup length, and redundancy within the search space); disentangling these factors is left for future work.
The gate-periodicity inductive-bias hypothesis for EEG's oscillatory structure remains unvalidated, since we did not build a parameter-matched classical control (e.g., learned Fourier features) to isolate it from the generic benefit of a compact head; nor do we claim to have sidestepped the barren-plateau problem, as we never measured gradient variance (the compact head size relative to classical MLPs is a parameter-count observation, and classical MLP heads in fact scale linearly, not exponentially, with input dimensionality). Two further limitations bound the scope: our evaluations rely on classical simulators, so resilience to the decoherence, crosstalk, and gate errors of physical NISQ hardware remains uncharacterized; and the search space and encoding strategies were tailored to specific EEG channel configurations, so scaling to higher-density modalities such as fMRI may require more advanced quantum state preparation and dimensionality reduction techniques.

Future work should prioritize deploying Q-DIVER on physical quantum processors to evaluate robustness against realistic noise, potentially integrating hardware-aware noise-mitigation penalties into the DiffQAS objective; a parameter-matched classical control (e.g., learned Fourier features) would help isolate whether the observed compactness benefit is specific to quantum gates or more generally to a small, periodic-basis head. Extending this methodology to cross-subject, zero-shot scenarios and multimodal brain foundation models (e.g., joint EEG-fMRI decoding) is a further step toward clinical utility.

\section*{\textbf{Acknowledgment}}
{\small
The authors extend their gratitude to the members of the Connectome Lab for their invaluable support and critical contributions to the development of this study. This work was supported by the National Research Foundation of Korea (NRF) grant funded by the Korea government (MSIT) (No. 2021R1C1C1006503, RS-2023-00266787, RS-2023-00265406, RS-2024-00421268, RS-2024-00342301, RS-2024-00435727, RS-2025-25457239, RS-2021-NR061370, NRF-2021M3E5D2A01022515, and NRF-2021S1A3A2A02090597), by the Researchers Program through Seoul National University (No. 200-20250071, 200-20250049, 200-20250116, 200-20250115, 200-20250113, 0670-20250039, 200-20260009). Additional support was provided by the Institute of Information \& Communications Technology Planning \& Evaluation (IITP) grant funded by the Korea government (MSIT) [No. RS-2021-II211343, Artificial Intelligence Graduate School Program, Seoul National University] and by the Global Research Support Program in the Digital Field (RS-2024-00421268). This work was also supported by the Artificial Intelligence Industrial Convergence Cluster Development Project funded by the Ministry of Science and ICT and Gwangju Metropolitan City, by the Korea Brain Research Institute (KBRI) basic research program (25-BR-05-01), by the Korea Health Industry Development Institute (KHIDI) and the Ministry of Health and Welfare, Republic of Korea (HR22C1605), and by the Korea Basic Science Institute (National Research Facilities and Equipment Center) grant funded by the Ministry of Education (RS-2024-00435727). We acknowledge the National Supercomputing Center for providing supercomputing resources and technical support (KSC-2023-CRE-0568, KSC-2024-CRE-0198, KSC-2025-CRE-0340). An award for computer time was provided by the U.S. Department of Energy’s (DOE) ASCR Leadership Computing Challenge (ALCC). This research used resources of the National Energy Research Scientific Computing Center (NERSC), a DOE Office of Science User Facility, under ALCC award m4750-2024, and supporting resources at the Argonne and Oak Ridge Leadership Computing Facilities, U.S. DOE Office of Science user facilities at Argonne National Laboratory and Oak Ridge National Laboratory.
}

\bibliographystyle{ieeetr}
\bibliography{references}

\end{document}